# First-principles investigation of exciton binding energies, photovoltaic performance, and band alignment of nitride perovskites

Xian Zi[1], Gang Tang[2,*], Jiawang Hong[1, #]

[1]School of Aerospace Engineering, Beijing Institute of Technology, Beijing, 100081, China

[2] School of Interdisciplinary Science, Beijing Institute of Technology, Beijing 100081, China

E-mails:

[#]Jiawang Hong: hongjw@bit.edu.cn;

[*]Gang Tang: gtang@bit.edu.cn;

**Abstract:**

Polar nitride perovskites have attracted increasing interest as potential lead-free photovoltaic absorbers. We use first-principles calculations to assess exciton binding, photovoltaic efficiency, and band alignment in eight polar nitride perovskites as candidate lead-free absorbers. The Wannier–Mott model yields exciton binding energies of 5.81–61.42 meV with electronic screening alone and 0.03–1.99 meV with static screening that includes the ionic contribution. All eight compounds exhibit strong calculated optical absorption. $CeTaN_3$ combines a dipole-allowed direct band gap of 1.14 eV with the highest calculated spectroscopic limited maximum efficiency (SLME), 32.7% at an absorber thickness of 1 μm. Among the seven indirect-gap compounds, $CeNbN_3$ has the highest SLME (26.6% at the same thickness), consistent with the small separation between its fundamental gap and lowest dipole-allowed direct transition. Optical transition energies distinguish candidates with similar fundamental gaps, while band alignment helps assess compatibility with charge transport layers.

# 1. Introduction

Nitride perovskites with the general formula $ABN_3$ have attracted increasing attention owing to their promising ferroelectric and piezoelectric properties and potential for integration with silicon-based complementary metal-oxide-semiconductor (CMOS) technologies [1,2,3]. Despite these attractive functional properties, experimental progress in nitride perovskites has been slow, largely due to the difficulties associated with synthesizing oxygen-free nitrides. Following the first synthesis of $TaThN_3$ in 1995 [4], it was not until 2021, approximately 26 years later, that significant progress was achieved with the synthesis of $LaReN_3$ [5] and polar $LaWN_3$ [2]. Subsequently, $CeWN_3$ and $CeMoN_3$ thin films were successfully synthesized using high-throughput experimental methods [6], while high-pressure synthesis yielded an orthorhombic polar $Pna2_1$ phase of nitrogen-deficient $LaWN_{3-\delta}$ [7]. More recently, switchable ferroelectricity has been experimentally demonstrated in epitaxial $CeTaN_3$ thin films [3] and high-pressure-synthesized $CeTaN_{3-\delta}$ [8]. These advances demonstrate the growing experimental accessibility of nitride perovskites and provide a foundation for exploring their functional properties and potential applications.

Beyond their ferroelectric and piezoelectric functionalities, the optoelectronic properties of nitride perovskites have stimulated considerable interest in photovoltaic applications. Compared with conventional oxide perovskites, the higher N-2*p* states and strong metal–nitrogen hybridization offer opportunities to achieve narrower band gaps suitable for visible-light absorption [1,9,10]. First-principles calculations have identified $CeTaN_3$ and $CeNbN_3$ as promising photovoltaic absorbers with favorable band gaps and strong optical absorption [10]. However, Xiao et al. reported relatively large carrier effective masses and deep-level defects in several nitride perovskites, raising concerns about their suitability for high-performance photovoltaic applications [11]. Experimentally, Smaha et al. investigated $LaWN_3$ thin films and demonstrated a strong dependence of their optical absorption and electrical transport properties on cation stoichiometry [12]. Subsequent theoretical studies have explored the ferroelectric and photovoltaic properties of $Pna2_1$-$LaWN_3$ [13], as well as the pressure-dependent optical responses, excitonic effects, and photovoltaic efficiencies of $LaMoN_3$ [14]. More recently, a systematic investigation of eight nitride perovskites revealed room-temperature intrinsic carrier mobilities of approximately 2–23 $cm^2V^{-1}s^{-1}$ and identified their dominant carrier-scattering mechanisms [15]. Together, these studies have provided important insights into the electronic structures, defect characteristics, optical properties, and carrier transport behavior of nitride perovskites.

Nevertheless, favorable band gaps, strong optical absorption, and appreciable carrier mobilities alone are insufficient to establish the photovoltaic potential of these materials. Photovoltaic performance also depends on photoexcited electron–hole interactions, energy-level alignment with charge transport layers, and the interplay between optical absorption and carrier recombination. In particular, the fundamental band gap does not necessarily coincide with the onset of dipole-allowed direct optical transitions, especially in indirect-gap semiconductors. The energy difference between these transitions influences the available optical absorption and the recombination correction adopted in the spectroscopic limited maximum efficiency (SLME) framework [16]. Furthermore, exciton binding energies depend on carrier effective masses and dielectric screening, both of which govern the strength of electron–hole Coulomb interactions [17,18]. The absolute positions of the conduction and valence band edges are also essential for assessing the energetic compatibility between absorbers and charge transport materials. Although some of these properties have been examined in individual nitride perovskites, a systematic comparative assessment integrating exciton binding, band alignment, and photovoltaic conversion efficiency across different compositions remains limited.

In this work, we systematically investigate the optoelectronic and photovoltaic properties of eight polar nitride perovskites: $CeTaN_3$, $CeNbN_3$, $LaWN_3$, $LaMoN_3$, $ScWN_3$, $ScMoN_3$, $YWN_3$, and $YMoN_3$, using first-principles calculations. Based on the calculated electronic structures and dielectric properties, the exciton binding energies are estimated within the Wannier–Mott model by considering electronic and static dielectric screening as two limiting cases. The optical absorption spectra and transition dipole matrix elements are subsequently analyzed to elucidate the relationship between electronic structure and optical absorption. The theoretical photovoltaic conversion efficiencies are evaluated within the SLME framework, taking into account optical absorption, absorber thickness, and an estimated nonradiative recombination contribution. To further assess their potential for photovoltaic device applications, the vacuum-referenced band-edge positions are calculated and compared with the energy levels of representative electron and hole transport materials. By integrating these complementary properties, our study provides a comprehensive assessment of the intrinsic photovoltaic potential of nitride perovskites and offers theoretical guidance for the selection of promising absorbers and compatible charge transport layers.

## 2. Methods

First-principles calculations were performed within the framework of density functional theory (DFT) using the Vienna Ab initio Simulation Package (VASP) [19,20]. The interactions between the valence electrons and ionic cores were described using the projector augmented-wave (PAW) method [21,22], and the exchange–correlation functional was treated using the Perdew–Burke–Ernzerhof functional revised for solids (PBEsol) [23]. A plane-wave cutoff energy of 500 eV and a reciprocal-space k-point spacing of 0.03 $Å^{-1}$ were employed. Both the lattice parameters and atomic positions were fully relaxed, with an electronic energy convergence criterion of $10^{-6}$ eV and a force convergence threshold of $10^{-3}$ eV $Å^{-1}$.

The electronic structures and band gaps were calculated using the HSE06 hybrid functional [24]. The electron and hole effective masses were obtained from the interpolated HSE06 band dispersions near the conduction-band minimum and valence-band maximum using the AMSET package [25], with an interpolation factor of 20. Owing to computational resource constraints, the electronic and ionic dielectric responses were evaluated at the PBEsol level using density functional perturbation theory (DFPT) [26]. The total static relative dielectric tensor is the sum of its electronic and ionic contributions, $\varepsilon_{stat} = \varepsilon_{ele} + \varepsilon_{ion}$. For the isotropic Wannier–Mott estimates [17,18], each scalar dielectric constant was taken as mean value of the traces of the corresponding relative dielectric tensors, $\varepsilon_{ele} = Tr(\varepsilon_{ele})/3$ and $\varepsilon_{ion} = Tr(\varepsilon_{ion})/3$. The diagonal Cartesian components of the electronic and ionic relative dielectric tensors are provided in Table S1. This combination of HSE06 effective masses and PBEsol dielectric screening is an approximation, and its quantitative effect on the estimated binding energies has not been evaluated.

The absolute band-edge positions with respect to the vacuum level were determined by aligning the electrostatic potentials of the bulk and slab structures. The slab models were constructed using the Surfaxe package [27], with equivalent surface terminations on both sides to minimize spurious electrostatic effects associated with a net slab dipole. The vacuum thickness was set to 20 Å, and the slab thickness was chosen to make sure the bonding length of central layers are equal to that of bulk materials. Surface energies were evaluated for the candidate orientations, and the lowest-surface-energy orientation among the considered candidates was selected for each material. In addition, dipole correction was applied during slab relaxation. The selected surface orientations were (010) for $CeTaN_3$, $ScWN_3$, $YWN_3$, and $YMoN_3$; (021) for $CeNbN_3$; $(10\bar{1})$ for $LaWN_3$ and $LaMoN_3$; and (001) for $ScMoN_3$.

The transition dipole matrix elements were calculated using the HSE06 hybrid functional, whereas the frequency-dependent dielectric function was computed at the PBEsol level within the random-phase approximation (RPA). The optical absorption coefficients were derived from the dielectric function [28]. A scissor correction based on the difference between the HSE06 and PBEsol band gaps was then applied to the absorption spectrum [14]. The resulting absorption coefficients were used as input to the spectroscopic limited maximum efficiency (SLME) calculations [16, 29–33], which evaluated the theoretical photovoltaic conversion efficiencies as a function of absorber thickness at 300 K under the standard AM1.5G solar spectrum. The scissor correction adjusts transition energies but does not reproduce HSE06 wavefunctions or transition matrix elements; the HSE06 TDM results and PBEsol-based RPA spectra are therefore interpreted as complementary approximations.

## 3. Results and Discussion

### 3.1 Crystal structures and electronic properties

Based on previous theoretical predictions [10,15,33,34], we selected eight stable polar nitride perovskites for a systematic investigation of their optoelectronic and photovoltaic properties. As illustrated in Fig. 1, all eight compounds feature a three-dimensional network of corner-sharing [*B*N6] octahedra and adopt three distinct polar structures. Specifically, $CeTaN_3$, $CeNbN_3$, $ScWN_3$, $YWN_3$, and $YMoN_3$ adopt the orthorhombic $Pmn2_1$ structure, while $ScMoN_3$ crystallizes in the orthorhombic $Pna2_1$ phase. Both $LaWN_3$ and $LaMoN_3$ exhibit rhombohedral $R3c$ symmetry. The optimized lattice parameters are summarized in Table 1 and agree well with previously reported theoretical values [10,15,33].

Table 1 also summarizes the calculated electron and hole effective masses and the band gaps obtained using the PBEsol and HSE06 functionals, with the HSE06 band structures presented in Fig. S1. The HSE06 functional consistently yields larger band gaps than PBEsol, ranging from 1.14 eV for $CeTaN_3$ to 2.06 eV for $ScWN_3$. Notably, $CeTaN_3$ and $CeNbN_3$, with band gaps of 1.14 and 1.61 eV, respectively, are relatively close to the optimal band gap of approximately 1.34 eV predicted by the Shockley–Queisser limit for single-junction solar cells. Among the eight compounds, $CeTaN_3$ is the only direct-gap semiconductor, whereas the remaining seven nitride perovskites exhibit indirect band gaps. The electron and hole effective masses range from 0.511 to 1.829 $m_0$ and from 0.340 to 2.680 $m_0$, respectively. In six of the eight compounds, the electron effective masses are smaller than the corresponding hole effective masses; these Ce-based materials are the exceptions. $CeTaN_3$ and $YWN_3$ exhibit the smallest electron effective masses of 0.511 and 0.530 $m_0$, respectively, while $CeTaN_3$ also has the smallest hole effective mass of 0.340 $m_0$. These fundamental electronic properties, together with the dielectric and optical responses discussed below, provide the basis for evaluating exciton binding energies and photovoltaic performance. Considering the complexity of the Ce-*f* orbital[35], for example, as shown in Fig. S1, the flat band in conduction band is mainly contributed by Ce-*f* orbital. Therefore, the calculations related to the band structure in this work are performed using the HSE06 method.

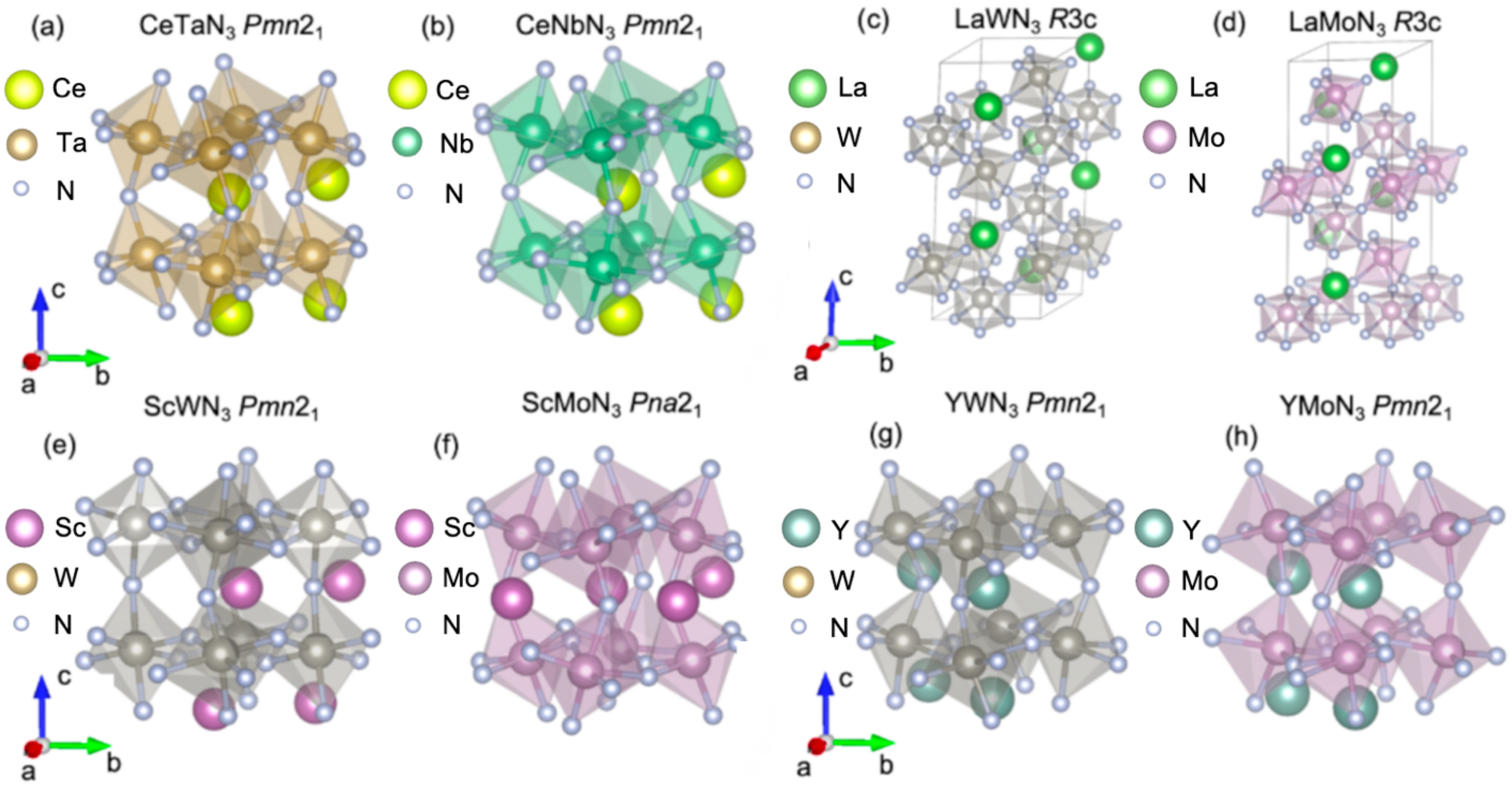

Figure 1. Optimized crystal structures of (a) $CeTaN_3$, (b) $CeNbN_3$, (c) $LaWN_3$, (d) $LaMoN_3$, (e) $ScWN_3$, (f) $ScMoN_3$, (g) $YWN_3$, and (h) $YMoN_3$. Panels (c) and (d) show the rhombohedral primitive cells of $LaWN_3$ and $LaMoN_3$, respectively.

Table 1. Calculated lattice parameters, electron and hole effective masses (in units of $m_0$), and band gaps obtained using the PBEsol and HSE06 functionals for the eight nitride perovskites. For each compound, the first and second rows present the calculated results of this work and reported values [10,15,33], respectively. The lattice angles α of $LaWN_3$ and $LaMoN_3$ are 60.39 and 60.24, respectively. The lattice parameters from the literature are given using the same crystallographic axis convention as adopted in this work.

| Material | Space group | a (Å) | b (Å) | c (Å) | $m_e^*$ | $m_h^*$ | $E_g$ (eV) PBEsol | $E_g$ (eV) HSE06 |
|---|---|---|---|---|---|---|---|---|
| $CeTaN_3$ | $Pmn2_1$ | 5.56 | 5.67 | 7.90 | 0.511 | 0.340 | 0.43 | 1.14 |
| | $Pmn2_1$[10] | 5.62 | 5.73 | 7.96 | | | | 1.33[15] |

| **Material** | **Space group** | **a (Å)** | **b (Å)** | **c (Å)** | $m_{\mathrm{e}}^{*}$ | $m_{\mathrm{h}}^{*}$ | $E_{\mathrm{g}}$ **(eV) PBEsol** | $E_{\mathrm{g}}$ **(eV) HSE06** |
|---|---|---|---|---|---|---|---|---|
| $CeNbN_3$ | $Pmn2_1$ | 5.69 | 5.74 | 7.89 | 1.385 | 0.902 | 0.62 | 1.61 |
| | $Pmn2_1$[10] | 5.65 | 5.78 | 7.93 | | | | 1.63[15] |
| $LaWN_3$ | $R3c$ | 5.62 | 5.62 | 5.62 | 1.829 | 1.912 | 0.93 | 1.68 |
| | $R3c$[15] | 5.65 | 5.65 | 5.65 | | | | 1.65[15] |
| $LaMoN_3$ | $R3c$ | 5.63 | 5.63 | 5.63 | 0.745 | 1.338 | 1.06 | 1.82 |
| | $R3c$[15] | 5.65 | 5.65 | 5.65 | | | | 1.80[15] |
| $ScWN_3$ | $Pmn2_1$ | 5.23 | 5.57 | 7.47 | 0.855 | 2.415 | 1.47 | 2.06 |
| | $Pmn2_1$[34] | 5.23 | 5.57 | 7.47 | | | | 2.35[15] |
| $ScMoN_3$ | $Pna2_1$ | 5.16 | 5.55 | 7.58 | 0.772 | 2.680 | 1.07 | 1.91 |
| | $Pna2_1$[34] | 5.16 | 5.55 | 7.57 | | | | 1.91[15] |
| $YWN_3$ | $Pmn2_1$ | 5.47 | 5.66 | 7.65 | 0.530 | 0.870 | 1.31 | 1.98 |
| | $Pmn2_1$[34] | 5.47 | 5.66 | 7.65 | | | | 1.93[15] |
| $YMoN_3$ | $Pmn2_1$ | 5.50 | 5.72 | 7.56 | 0.992 | 1.452 | 1.18 | 2.02 |
| | $Pmn2_1$[34] | 5.50 | 5.72 | 7.56 | | | | 2.01[15] |

## 3.2 Exciton binding energy

The exciton binding energy ($E_b$), a key parameter governing the dissociation of photoexcited electron–hole pairs, was estimated within the Wannier–Mott model [17,18]:

$$E_b(\varepsilon_{eff}) = \frac{\mu}{m_0} \frac{R_y}{{\varepsilon_{eff}}^2} \tag{1}$$

where $\mu$ is the reduced carrier mass, defined by $1/\mu = 1/m_{\mathrm{e}}^{*} + 1/m_{\mathrm{h}}^{*}$, $m_0$ is the free-electron mass, $R_y = 13.6057$ eV is the Rydberg energy, and $\varepsilon_{\mathrm{eff}}$ is the effective dielectric constant. The electron and hole effective masses used here are reported to three decimal places in Table 1, matching the inputs used to generate Fig. 2. The dielectric constants used in Eq. (1) were the mean diagonal elements of the electronic ($\varepsilon_{\mathrm{ele}}$) and static ($\varepsilon_{\mathrm{stat}}$) dielectric tensors. Within the model, the electronic estimate ($E_b^u$) includes only electronic screening, and the static estimate ($E_b^l$) includes the full static ionic contribution (Fig. 2).

The electronic and static estimates range from 5.81 to 61.42 meV and from 0.03 to 1.99 meV, respectively. $CeNbN_3$ has the largest electronic estimate (61.42 meV), which falls to 0.08 meV with static screening. $CeTaN_3$ has the lowest binding energies in both screening limits (5.81 and 0.03 meV). Its reduced mass of 0.204 $m_0$ is the smallest among the eight compounds. The pronounced static dielectric response of $CeTaN_3$ is consistent with previous calculations, which revealed a static dielectric constant exceeding 220 along the direction and attributed it to low-frequency infrared-active phonon modes with large mode effective charges [35]. $ScMoN_3$ has the largest static-screening estimate (1.99 meV).

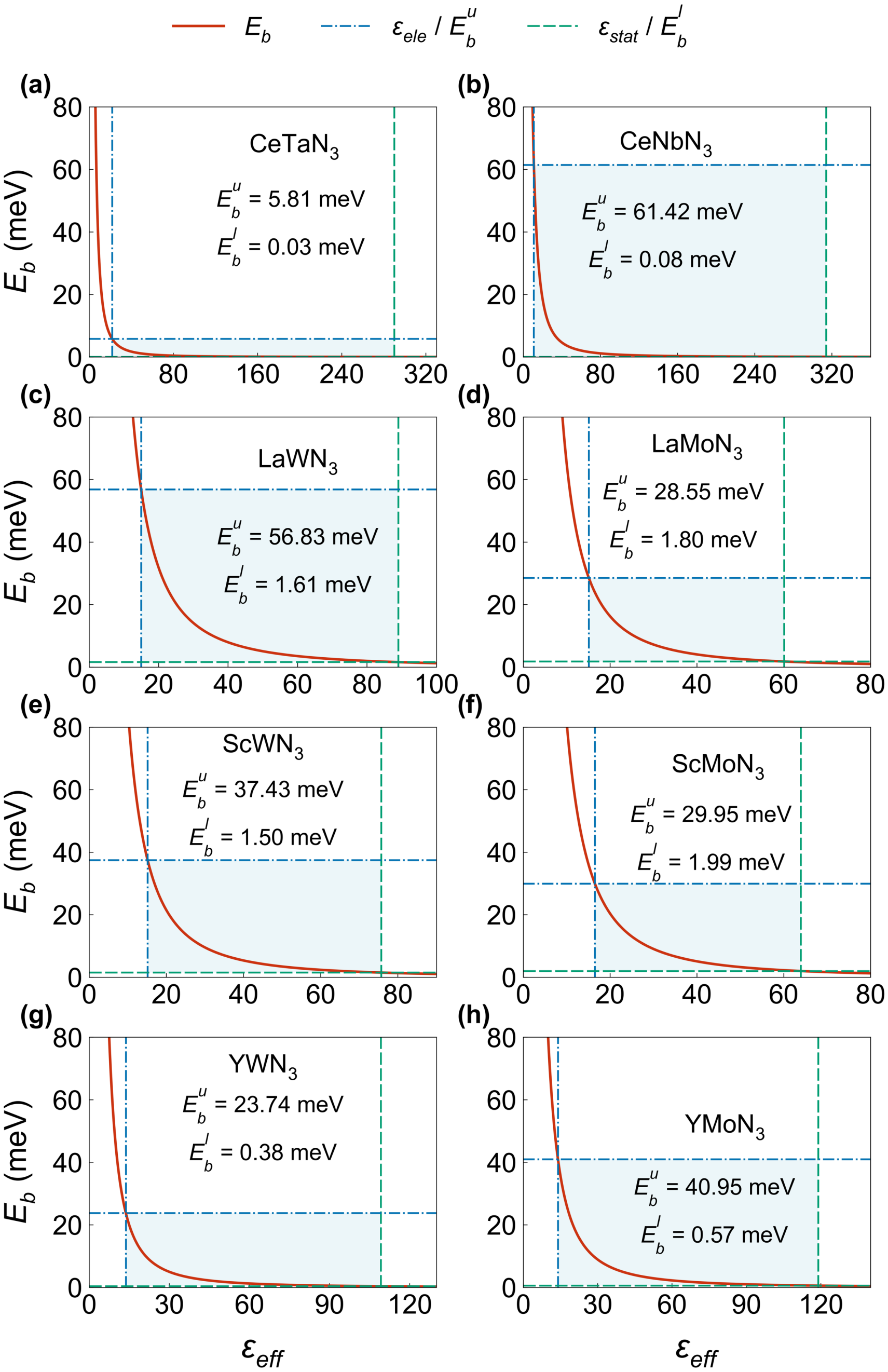

Figure 2. Exciton binding energy ($E_b$) versus effective dielectric constant ($\varepsilon_{eff}$) in the Wannier–Mott model for (a) $CeTaN_3$, (b) $CeNbN_3$, (c) $LaWN_3$, (d) $LaMoN_3$, (e) $ScWN_3$, (f) $ScMoN_3$, (g) $YWN_3$, and (h) $YMoN_3$. Reduced masses were calculated from Table 1. Blue dash-dotted and green dashed lines mark the electronic and static dielectric constants (vertical) and the corresponding binding energies (horizontal). Shading spans the two estimates. The PBEsol dielectric inputs are listed in Table S1; the electronic and static values provide estimates of the binding energy within this model.

The electronic dielectric constants of $LaWN_3$ and $LaMoN_3$ differ by about 1%. The ratio of their electronic estimates (1.99) is therefore close to the ratio of their reduced masses (1.95). The order reverses when static screening is included. The larger static dielectric constant of $LaWN_3$ offsets its larger reduced mass, giving a static binding energy of 1.61 meV compared with 1.80 meV in $LaMoN_3$.

For comparison, the experimentally reported exciton binding energies of representative photovoltaic materials, such as Si, CH3NH3PbI3 (MAPbI3), and CsPbI3, are approximately 15, 16, and 15 meV, respectively [36,37,38]. The electronic estimate for $CeTaN_3$ (5.81 meV) is below these reference values. Quantitative predictions for exciton dissociation would also require the screening relevant at the temperature of interest. In particular, the smaller PBEsol band gap of $CeTaN_3$ (0.43 eV, compared with 1.14 eV at HSE06) may lead to excessive electronic screening and an underestimated binding energy, but the magnitude of this bias cannot be determined without further calculations. A more accurate GW–BSE treatment may yield different results. Due to cost feasibility, the isotropic Wannier–Mott estimates obtained by the PBEsol method used in this work should be regarded as qualitative results, not quantitatively equivalent to GW–BSE results [14].

## 3.3 Optical absorption and photovoltaic efficiency

In addition to the fundamental band gap, the nature and strength of optical transitions play crucial roles in determining the light-harvesting capabilities of photovoltaic absorbers. As discussed in Section 3.1, $CeTaN_3$ is the only direct-gap semiconductor among the eight investigated nitride perovskites, whereas the remaining seven compounds exhibit indirect band gaps. The calculated squared magnitudes of the transition dipole matrix elements ($TDM^2$) reveal strong optical transitions near the $\Gamma$ point for $CeTaN_3$ and $CeNbN_3$, with $CeTaN_3$ exhibiting a particularly large $TDM^2$ at its direct band edge (Fig. S2). As shown in Figs. 3(a) and S3(a), all eight compounds exhibit strong optical absorption, with absorption coefficients reaching the order of $10^5$ $cm^{-1}$ above their respective absorption onsets. Notably, $CeTaN_3$ exhibits the lowest absorption onset, followed by $CeNbN_3$, enabling more effective utilization of the solar spectrum. These results are consistent with previous theoretical predictions by Ha et al. [10], who reported that the absorption coefficients of $CeTaN_3$ and $CeNbN_3$ are comparable to or even higher than those of well-established photovoltaic absorbers such as GaAs and $MAPbI_3$.

To quantitatively evaluate the photovoltaic potential of these nitride perovskites, we calculated their spectroscopic limited maximum efficiencies (SLMEs), which account for the optical absorption spectrum, absorber thickness, and an estimated nonradiative recombination contribution within the detailed-balance framework [16,31]. As shown in Figs. 3(b) and S3(b), the SLMEs increase rapidly with increasing absorber thickness and gradually approach saturation. At an absorber thickness of 1 μm, the calculated SLMEs are approximately 32.7%, 26.6%, 17.2%, 10.0%, 17.7%, 18.1%, 18.3%, and 18.8% for $CeTaN_3$, $CeNbN_3$, $LaWN_3$, $ScWN_3$, $LaMoN_3$, $YMoN_3$, $YWN_3$, and $ScMoN_3$, respectively. Remarkably, $CeTaN_3$ achieves an SLME exceeding 32% at an absorber thickness of only 0.4 μm, surpassing previously reported values for $CuInSe_2$ (28.8%), $AgInTe_2$ (27.6%), and CuAu-type $CuInS_2$ (approximately 29%) at the same thickness [16,39].

A comparison between $CeNbN_3$ and $LaWN_3$ further illustrates the importance of optical transition characteristics beyond the fundamental band gap. Despite their similar fundamental band gaps of 1.61 and 1.68 eV, respectively, the energy difference between the lowest dipole-allowed direct transition and the fundamental band gap ($\Delta E = E_g^{da} - E_g$) is considerably smaller for $CeNbN_3$ (84.39 meV) than for $LaWN_3$ (283.14 meV). This smaller energy difference, together with the stronger optical transition matrix elements, contributes to the earlier absorption onset and higher SLME of $CeNbN_3$. Composition-dependent variations are also observed upon B-site substitution. Replacing W with Mo significantly enhances the SLME of the Sc-based compounds, accompanied by a reduction in the fundamental band gap from 2.06 to 1.91 eV. The corresponding SLME increases slightly for La and decreases slightly for Y at an absorber thickness of 1 μm. Conversely, the Sc compound ranks lowest among the W-containing nitrides but highest among the Mo-containing nitrides. Neither the A-site nor the B-site cation alone accounts for the SLME trends across this series.. These results demonstrate that the theoretical photovoltaic efficiency of nitride perovskites is governed not only by the fundamental band gap but also by the energy and strength of dipole-allowed optical transitions, which collectively determine the optical absorption characteristics and the estimated recombination losses within the SLME framework. The energy differences for all eight compounds are listed in Table S1.

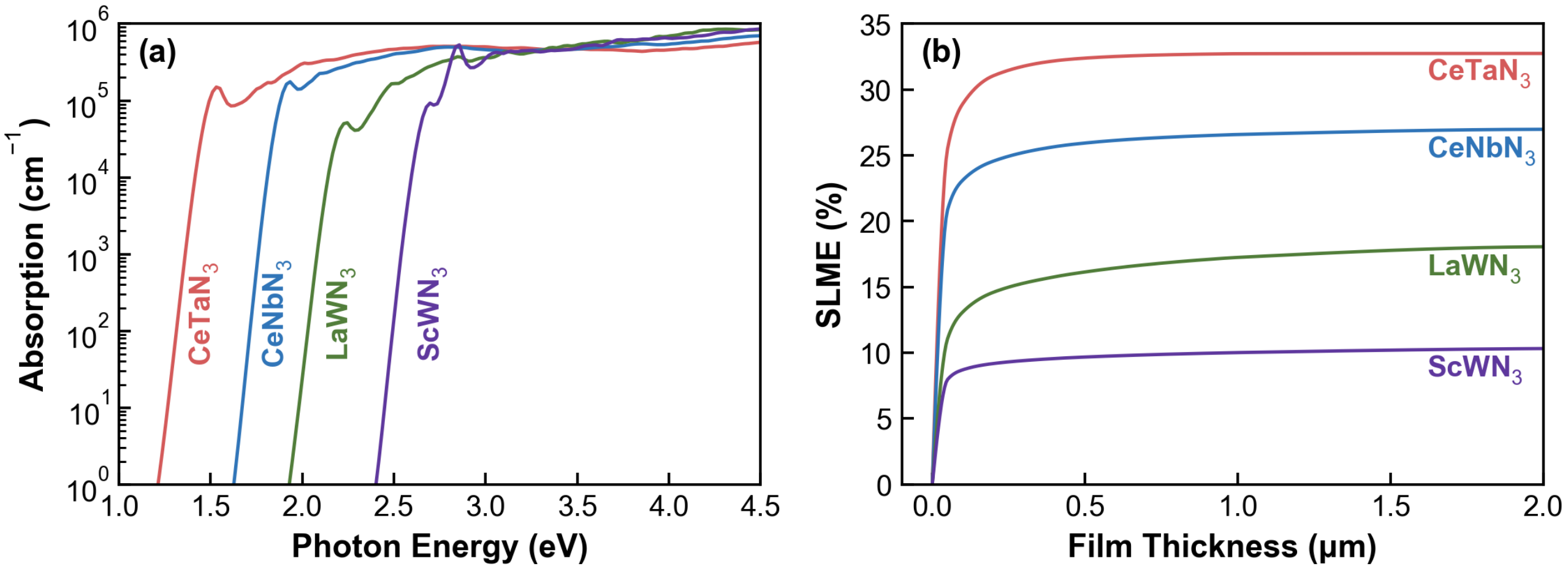

Figure 3. (a) Optical absorption coefficients corrected to the HSE06 band gaps using the scissor correction and (b) related spectroscopic limited maximum efficiencies (SLMEs) as functions of absorber thickness for $CeTaN_3$, $CeNbN_3$, $LaWN_3$, and $ScWN_3$.

## 3.4 Band alignment

Despite the favorable intrinsic optoelectronic properties and high theoretical photovoltaic efficiencies discussed above, efficient carrier extraction also requires appropriate energy-level alignment between the photovoltaic absorber and charge transport layers [40,41]. To further assess the potential of nitride perovskites for photovoltaic device applications, we calculated their absolute band-edge positions by aligning the electrostatic potentials of the bulk and slab structures (Fig. S4). Figure 4 compares the calculated band-edge positions of the eight nitride perovskites with those of MAPbI3 and representative electron transport layers (ETLs) and hole transport layers (HTLs) reported in the literature [42,43].

Except for $CeTaN_3$, the conduction band minima (CBMs) and valence band maxima (VBMs) of the nitride perovskites range from −4.66 to −4.21 eV and from −6.57 to −5.96 eV, respectively. Compared with $MAPbI_3$, these seven compounds exhibit deeper CBMs and VBMs by 0.31–0.76 eV and 0.56–1.17 eV, respectively, suggesting that charge transport materials conventionally employed in halide perovskite solar cells may require reconsideration for nitride perovskite absorbers.

Regarding electron extraction, $WO_x$ exhibits favorable conduction band alignment with $CeNbN_3$ and $LaMoN_3$, with small downhill offsets of 0.03 and 0.04 eV, respectively. Similarly, $SnO_2$ shows small downhill conduction band offsets of 0.05 eV for $YWN_3$ and 0.09 eV for both $ScMoN_3$ and $YMoN_3$. Such small offsets are desirable for electron extraction while minimizing potential energy losses. However, $WO_x$ introduces uphill offsets of 0.13 and 0.28 eV for $ScWN_3$ and $LaWN_3$, respectively, which may hinder electron extraction. Although CdSe provides energetically downhill electron transfer for all seven compounds, its relatively large conduction band offsets of 0.29–0.74 eV may lead to larger potential energy losses. These results indicate that the selection of ETLs should be tailored to the specific composition of the nitride perovskite absorber.

The valence band alignment imposes additional constraints on the selection of charge transport layers. The deep VBMs of $SnO_2$ (−7.90 eV) and $WO_x$ (−8.22 eV) are favorable for suppressing hole leakage into the ETLs. In contrast, the hole-extraction energy levels of conventional HTLs, including CuSCN, $Cu_2O$, CuI, and P3HT, range from −5.37 to −5.20 eV and are substantially higher than the VBMs of the investigated nitride perovskites. Even $Cu_2O$, which exhibits the smallest valence band offsets among the considered HTLs, introduces offsets of 0.59–1.20 eV for the seven compounds other than $CeTaN_3$. Although these offsets are energetically favorable for hole transfer, their large magnitudes may result in considerable energy losses and limit the achievable photovoltage. Therefore, identifying HTLs with deeper energy levels is particularly important for nitride perovskite-based solar cells.

$CeTaN_3$ exhibits distinctly different band alignment characteristics, with a CBM of −6.16 eV and a VBM of −7.30 eV, lying at least 1.50 and 0.73 eV below the corresponding band edges of the other nitride perovskites, respectively. Consequently, all three investigated ETLs, CdSe, $WO_x$, and $SnO_2$, introduce substantial uphill conduction band offsets of 1.21, 1.78, and 1.86 eV, respectively. Moreover, the smallest valence band offset among the considered HTLs is as large as 1.93 eV for $Cu_2O$. Despite its favorable direct band gap and low exciton binding energy, $CeTaN_3$ therefore faces considerable challenges in achieving efficient carrier extraction with conventional charge transport materials. The development of ETLs with larger electron affinities and HTLs with larger ionization energies is thus crucial for exploiting its photovoltaic potential.

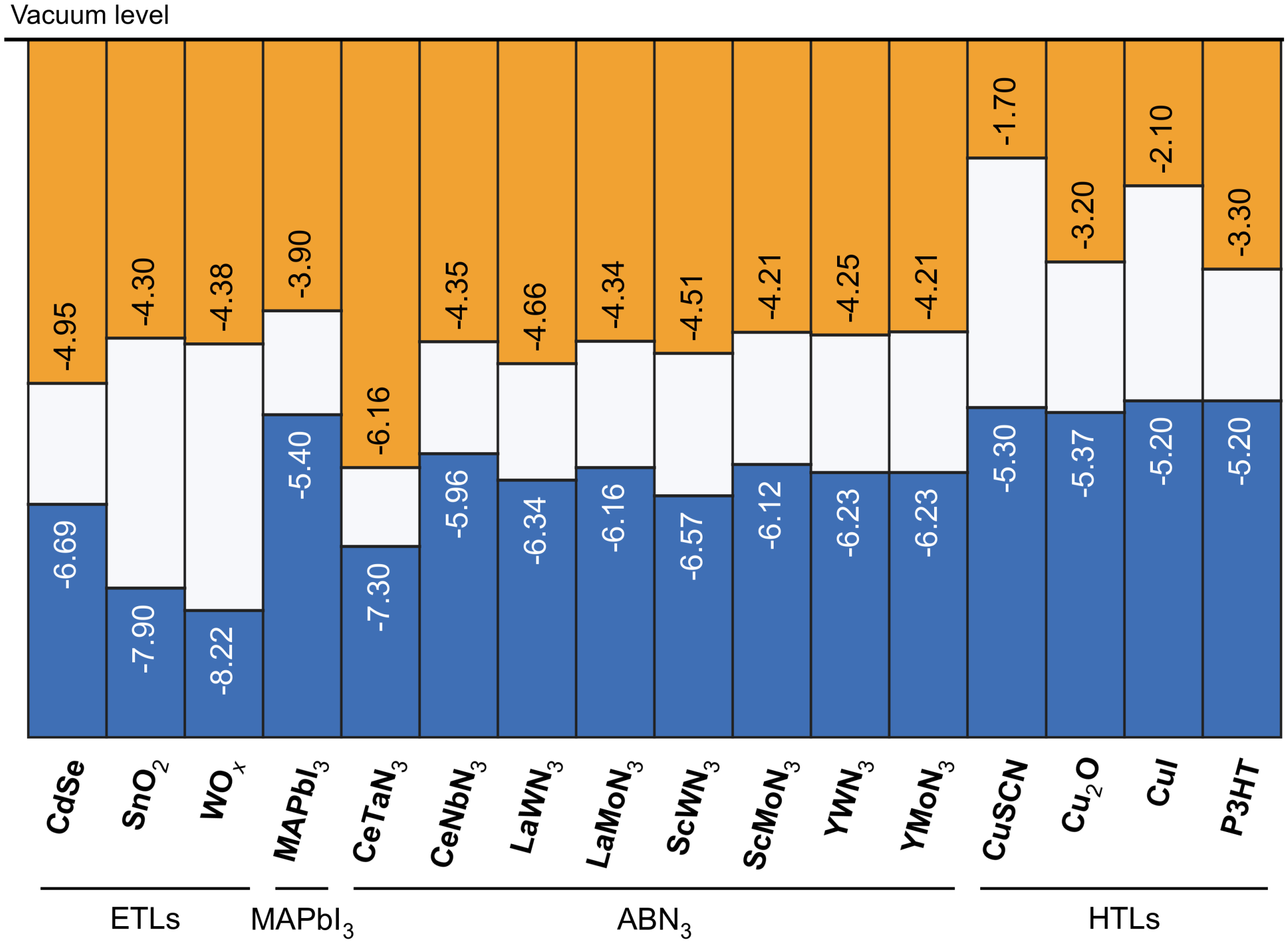

Figure 4. Vacuum-referenced energy-level alignment of the eight nitride perovskites with MAPbI3 and representative electron transport layers (ETLs: CdSe, SnO2, and WOx) and hole transport layers (HTLs: CuSCN, Cu2O, CuI, and P3HT). The band-edge positions of the nitride perovskites were calculated using the HSE06 hybrid functional, while the energy levels of the reference materials were taken from Refs. [42,43]. All energies are given in eV relative to the vacuum level.

## 4. Conclusions

In summary, we have systematically investigated the exciton binding energies, photovoltaic efficiencies, and band alignment of eight polar nitride perovskites using first-principles calculations. Within the Wannier–Mott model, the estimated exciton binding energies range from 5.81 to 61.42 meV with electronic screening and from 0.03 to 1.99 meV with static screening, highlighting the pronounced ionic contribution to dielectric screening. All eight compounds exhibit strong optical absorption, with absorption coefficients reaching the order of $10^5$ $cm^{-1}$ and calculated SLMEs ranging from 10.0% to 32.7% at an absorber thickness of 1 μm. Notably, $CeTaN_3$ combines a dipole-allowed direct band gap of 1.14 eV with the highest SLME of 32.7%, achieving an SLME exceeding 32% at an absorber thickness of approximately 0.4 μm. Among the indirect-gap compounds, $CeNbN_3$ exhibits the highest SLME of 26.6%, benefiting from the small energy separation of 84.39 meV between its fundamental band gap and the lowest dipole-allowed direct transition.

Regarding band alignment, the calculated band-edge positions referenced to the vacuum level reveal that nitride perovskites generally possess deeper conduction and valence band edges than $MAPbI_3$. While several compounds exhibit favorable conduction band alignment with $SnO_2$ or $WO_x$, $CeTaN_3$ possesses exceptionally deep conduction and valence band edges of −6.16 and −7.30 eV, respectively, imposing considerable challenges for the selection of compatible charge transport materials. Overall, our findings identify $CeTaN_3$ and $CeNbN_3$ as promising photovoltaic absorbers and highlight the importance of jointly considering exciton binding, optical transition properties, and band alignment in the rational design of nitride perovskite-based solar cells.

## Acknowledgments

The work at the Beijing Institute of Technology is supported by the National Natural Science Foundation of China (Grant Nos. 12172047). We thank Yutong Li for help with the analysis of Exciton binding energy.

## Statement on the Use of AI Tools

The authors acknowledge the use of Deepseek and Qwen to assist with code modification and manuscript polishing. All scientific analyses, interpretations, methodological decisions, and conclusions were developed independently by the authors. The authors reviewed and verified all AI-assisted outputs and take responsibility for the content of this manuscript.